\documentclass[11pt,a4paper]{article}
\usepackage[margin=22mm,top=21mm,bottom=21mm]{geometry}
\usepackage[T1]{fontenc}
\usepackage{lmodern}
\usepackage{amsmath,amssymb,bm}
\usepackage{graphicx}
\usepackage{placeins}
\usepackage{flafter}
\usepackage{booktabs,longtable,array,calc}
\usepackage{xcolor}
\definecolor{linktone}{RGB}{29,67,100}
\usepackage[unicode,colorlinks=true,allcolors=linktone,pdfdisplaydoctitle=true]{hyperref}
\usepackage{orcidlink}

\begin{document}
\hypersetup{
  pdftitle={Vacuum selection and competing symmetry-breaking patterns in the SU(5)× SU(3)\_H fake GUT},
  pdfauthor={Boliang Yu, Ruixin Zhou}
}
\begin{center}
{\Large\bfseries Vacuum selection and competing symmetry-breaking patterns in the \(SU(5)\times SU(3)_H\) fake GUT\par}
\medskip
{\large Boliang Yu\,\orcidlink{0009-0006-4664-5068}\textsuperscript{*}
\quad Ruixin Zhou\,\orcidlink{0009-0004-9303-6674}\par}
\smallskip
{\small\itshape School of Physics and Astronomy, Shanghai Jiao Tong University\\
800 Dongchuan Road, Shanghai 200240, China\par}
{\small \textsuperscript{*}Corresponding author \href{mailto:yuboliang@sjtu.edu.cn}{yuboliang@sjtu.edu.cn}\par}
\end{center}
\section{Abstract}\label{abstract}

The \(SU(5)\times SU(3)_H\) fake grand unified theory preserves the Standard Model (SM) gauge symmetry when the bifundamental has rank two with equal nonzero singular values and the adjoint is scalar on its support. What makes this configuration the ground state? We give a tree level criterion that reduces the global comparison to the sign of the color-triplet squared mass on a specified domain of couplings. Along a path that lowers the adjoint mass parameter, the SM vacuum is still the unique minimum when this squared mass vanishes. The third singular value then grows continuously. A subsequent first-order transition takes the adjoint expectation value to zero while the bifundamental retains rank three. On a separate path, a rank-one vacuum with split adjoint eigenvalues becomes the global minimum while all physical scalar squared masses at the SM vacuum are positive. The rank-one vacuum has unbroken Lie algebra \(\mathfrak{su}(4)\oplus\mathfrak u(1)^2\). The two vacua coexist on a local surface in the original couplings.

\section{1. Introduction}\label{introduction}

In a gauge theory with scalar fields, the vacuum determines which gauge symmetries survive. The electroweak Higgs vacuum gives mass to the \(W\) and \(Z\) bosons and leaves electromagnetism unbroken. A unified theory uses the same principle to recover the Standard Model from a larger gauge group. If the scalar potential has minima with different unbroken subgroups, their relative energies determine whether the ground state preserves the Standard Model gauge group.

In conventional \(SU(5)\) unification the quarks and leptons of one generation belong to a \(\overline{\mathbf 5}\) and a \(\mathbf{10}\) \cite{georgi-glashow-1974}. Fake grand unification can reproduce the same Standard Model charges when the light quarks come from chiral \(SU(5)\) multiplets and the light leptons come mainly from a second gauge factor \cite{ibe-et-al-2019}. The scalar vacuum then has to leave a subgroup whose generators give both sets of fermions their observed charges.

To account for charge quantization, Ibe et al.~embedded the second gauge factor \(U(2)_H\) in \(SU(3)_H\) \cite{ibe-et-al-2019,ibe-et-al-2022}. Their \(SU(5)\times SU(3)_H\) model uses a bifundamental scalar \(\phi_3\) to pair the three horizontal directions with directions in \(SU(5)\). In the proposed SM vacuum, two pairs have equal nonzero amplitudes. Weak \(SU(2)\) acts on this pair in both gauge spaces, color \(SU(3)\) acts on the three unused \(SU(5)\) columns, and a combination of diagonal generators gives hypercharge. The horizontal adjoint \(A\) distinguishes the third horizontal direction from the first two \cite{ibe-et-al-2022}.

Why should the third direction stay empty? With \(A=0\), the quartic with positive coupling \(\kappa\) and invariant \(\operatorname{Tr}[(\phi_3\phi_3^\dagger)^2]\) favors three equal amplitudes at fixed total norm \cite{li-1974,schellekens-2018}. A nonzero adjoint can give the fluctuation into the third row and an unused color column a positive squared mass \cite{ibe-et-al-2022}. This explains the cost of a small fluctuation. To decide whether the proposed vacuum is the ground state, one must also compare configurations in which both scalar fields change by finite amounts. Coexisting minima of different symmetry are known for a square bifundamental \cite{bai-dobrescu-2018}. Here the independent adjoint can change its eigenvalue spectrum as well.

We study the renormalizable potential of \(A\) and \(\phi_3\) at tree level and zero temperature. Minimizing over the bifundamental for a fixed adjoint reduces the energy comparison to two independent adjoint eigenvalues. A sum of nonnegative terms gives a global criterion for the SM stationary solution and fixes the configurations that attain equality. We also compare the reduced stationary energies where that criterion no longer decides the ordering.

We use two paths to see how the ground state changes. On the adjoint mass path only the adjoint mass parameter \(m_A^2\) decreases, and both vacuum expectation values (VEVs) adjust. The color-triplet squared mass marks the end of the SM region. A third singular value then grows continuously. On the quartic coupling path we lower the quartic that favors equal singular values and adjust the bifundamental mass parameter to keep the SM stationary solution fixed. The adjoint eigenvalue splitting favors a rank-one competitor, which becomes the ground state before the SM vacuum loses local stability. Figure 1 shows how the two paths change the symmetry.

\begin{figure}[htbp]
\centering\includegraphics[width=0.96\linewidth]{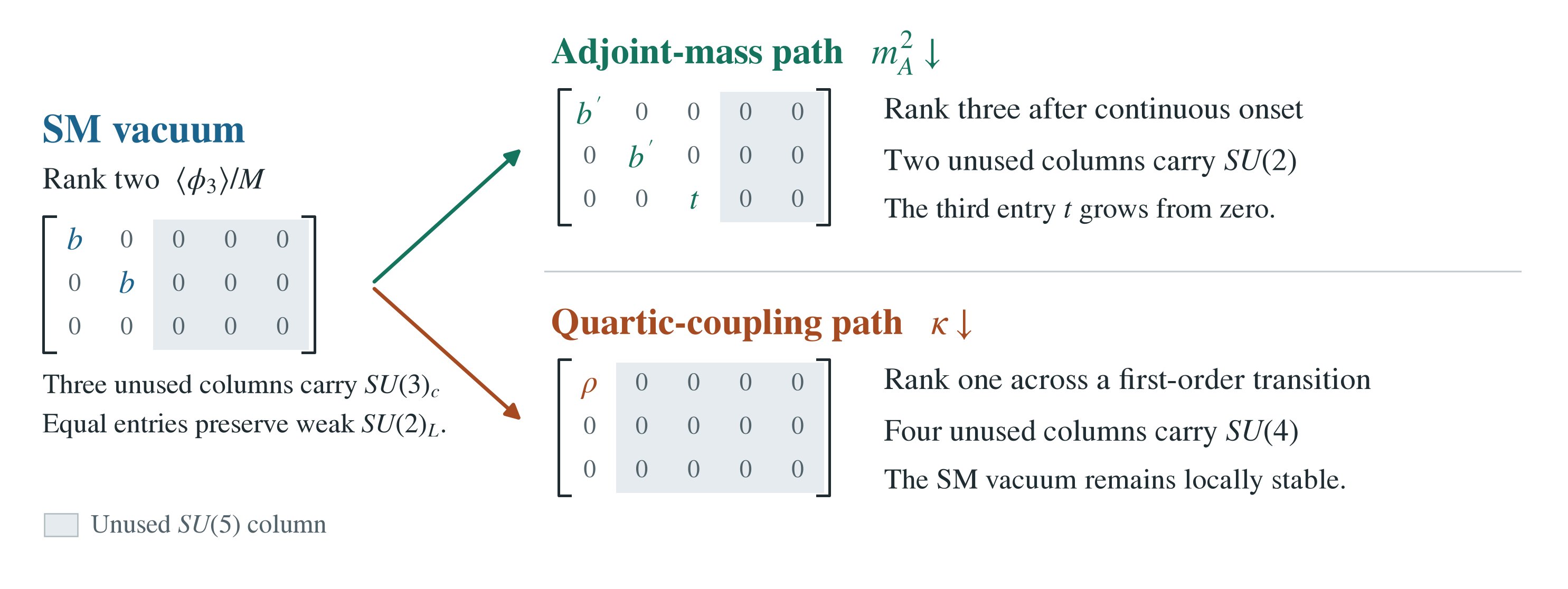}
\par\smallskip\begin{minipage}{.94\linewidth}\small \textbf{Figure 1.} Representative bifundamental VEVs on two distinct paths, in units of a reference mass \(M\). The symbols \(b,b',t,\rho\) mark the nonzero matrix entries. The shaded columns are unused by the bifundamental. Rotations on them give \(SU(3)\) at rank two, \(SU(2)\) at rank three, and \(SU(4)\) at rank one. In the SM vacuum the equal bifundamental amplitudes and the degenerate adjoint pair also preserve the diagonal weak \(SU(2)\). The upper path opens a third singular value continuously. The lower path reaches a different minimum at a first-order transition while the SM vacuum remains locally stable.\end{minipage}\end{figure}

\FloatBarrier
\section{2. Scalar fields and the SM vacuum}\label{scalar-fields-and-the-sm-vacuum}

The adjoint \(A\) is a traceless Hermitian \(3\times3\) matrix. The bifundamental \(\phi_3\) is a complex \(3\times5\) matrix with transformation \(\phi_3\mapsto U_H\phi_3 U_5^T\), where \(U_H\in SU(3)_H\) and \(U_5\in SU(5)\). We use the reference mass \(M\) as our unit. Fields of dimension one are divided by \(M\), squared masses and bilinears by \(M^2\), and the potential by \(M^4\). Define \[X=\phi_3\phi_3^\dagger\succeq0,\qquad T=\operatorname{Tr}A^2,\qquad S=\operatorname{Tr}X .
\tag{1}\] Every positive semidefinite \(X\) is realized by a bifundamental. All factorizations of that \(X\) are gauge equivalent under \(SU(5)\). The pair \((A,X)\) thus retains the relative orientation of the two fields.

The scalar potential of Ref. \cite{ibe-et-al-2022} takes the form \[\begin{aligned}
V={}&-m_A^2T+\Lambda T^2+\gamma\operatorname{Tr}A^3
       -m_\phi^2S+\lambda S^2+\kappa\operatorname{Tr}X^2\\
    &+R\,TS+C\operatorname{Tr}(A^2X)-D\operatorname{Tr}(AX).
\end{aligned}\tag{2}\] The mass parameters are \((m_A^2,m_\phi^2)=(\mu_A^2,\mu_\phi^2)/M^2\), and the cubic couplings are \((\gamma,D)=(\mu_{3A},\mu_{3\phi A})/M\). The quartics \((\lambda,\kappa,R,C)\) correspond to \((\lambda_{1\phi},\lambda_{2\phi},\lambda_{1\phi A},\lambda_{2\phi A})\). The identity \(\operatorname{Tr}A^4=T^2/2\) leaves one independent adjoint quartic, \(\Lambda=\lambda_{1A}+\lambda_{2A}/2\). We follow the positive parameter convention of Ref. \cite{ibe-et-al-2022}, including the named coefficients that multiply explicit minus signs in (2).

Let \(I\) denote the \(3\times3\) identity and \(P\) a rank-two projector in the horizontal space. A configuration with SM gauge symmetry has the form \[A=a(3P-2I),\qquad X=xP,\qquad x>0.
\tag{3}\] Here \(a=v_A/M\) and \(x=v_3^2/M^2\), with \(v_A\) the adjoint eigenvalue on the support of \(X\) and \(v_3\) either of the two equal nonzero singular values of the bifundamental in physical units. Its unbroken Lie algebra is \(\mathfrak{su}(3)_c\oplus\mathfrak{su}(2)_L\oplus\mathfrak u(1)_Y\). Appendix A derives (3) from the common stabilizer and shows that the classification includes every SM orbit.

Choose a stationary SM solution and write \(V_{\rm SM}\) for its energy at the same input couplings. Write \(V_{\min}\) for the global minimum of \(V\). In the basis \(P=\operatorname{diag}(1,1,0)\), a color-triplet fluctuation of amplitude \(\sqrt y\) changes \(X\) to \(\operatorname{diag}(x,x,y)\) with \(y\geq0\). At fixed \(a,x\) the change is \[V(A,X)-V_{\rm SM}=m_{\mathrm{col}}^2y+(\lambda+\kappa)y^2,\qquad
m_{\mathrm{col}}^2=3Ca^2+3Da-2\kappa x .
\tag{4}\] With canonical scalar kinetic terms, the coefficient of \(y\) is the squared mass of the physical \((\mathbf3,\mathbf1)_{+2/3}\) scalar. It is also the one-sided derivative at \(y=0\). A negative value implies a local instability. A positive value only establishes the energy cost of this fluctuation.

At fixed \(A\), the term \(\kappa\operatorname{Tr}X^2\) penalizes the blocks of \(X\) that connect distinct adjoint eigenspaces. Deleting those blocks preserves positivity and leaves all other terms in the potential unchanged. Thus every global minimum has \([A,X]=0\) for \(\kappa>0\). In the common eigenbasis write \(a_i\) for the adjoint eigenvalues and \(x_i\geq0\) for the eigenvalues of \(X\), the squared singular values of \(\phi_3\). For positive \(\lambda,\kappa\), the strictly convex minimization at fixed \(A\) gives \[x_i=\frac{\max(0,u_i-2\lambda S)}{2\kappa},\qquad
S=\sum_i x_i,\qquad u_i=m_\phi^2-RT-Ca_i^2+Da_i .
\tag{5}\] The linear coefficient \(u_i\) favors a nonzero \(x_i\) once it exceeds \(2\lambda S\). At the SM stationary solution the cost of increasing \(x_3\) is \(2\lambda S-u_3=m_{\mathrm{col}}^2\). Minimizing \(V\) over \(X\succeq0\) defines the reduced potential \(V_{\rm red}(A)\). It applies to finite changes of the adjoint eigenvalues as well. Related uses of orbit invariants in matrix Higgs potentials include Ref. \cite{frautschi-kim-1982}. Appendix A derives the reduced potential.

\section{3. When the color-triplet mass determines the ground state}\label{when-the-color-triplet-mass-determines-the-ground-state}

A sum of squares can single out vacua with a prescribed unbroken symmetry \cite{basecq-et-al-1989}. Here one square fixes the adjoint eigenvalues, and a second fixes the bifundamental on the repeated eigenspace. Consider a stationary SM solution with \(a,x>0\) and positive \(\lambda,\kappa\). The input couplings fix four auxiliary coefficients \(c,p,h,d\) by matching the potential. For arbitrary traceless Hermitian \(A\) and \(X\succeq0\), define \[F_a=(A-aI)(A+2aI),\qquad B=X+cF_a-\frac{x}{3a}(A+2aI),
\qquad \tau=T-6a^2,\quad s=S-2x .
\tag{6}\] Coefficient matching gives the identity \[\begin{aligned}
V-V_{\rm SM}={}&
\lambda\left(s+\frac{R\tau}{2\lambda}\right)^2
+\left(p-\frac{R^2}{4\lambda}\right)\tau^2
+h\operatorname{Tr}F_a^2
+\kappa\operatorname{Tr}B^2\\
&+d\operatorname{Tr}[(A-aI)^2X],\qquad d=\frac{m_{\mathrm{col}}^2}{9a^2}.
\end{aligned}\tag{7}\]

Let \((a,x)\) be a stationary solution with \(a,x>0\). Suppose \[\lambda>0,\quad \kappa>0,\quad h>0,\quad p-\frac{R^2}{4\lambda}>0 .
\tag{8}\] Then the SM orbit is the unique global minimum if and only if \(m_{\mathrm{col}}^2\geq0\).

To prove this, note that the last trace in (7) equals \(\|(A-aI)\phi_3\|_F^2\). For \(d\geq0\), the full expression is nonnegative. Equality requires \(F_a=B=0\), since \(h\) and \(\kappa\) are strictly positive. Tracelessness then fixes the eigenvalues of \(A\) to \((a,a,-2a)\). Setting \(B=0\) fixes \(X=xP\) on the repeated eigenspace. These two conditions still fix the orbit at \(d=0\). For \(d<0\), the variation (4) gives a lower energy. A related link between a scalar mass and the ordering of stationary energies occurs in two Higgs doublet models \cite{barroso-et-al-2006,ivanov-silva-2015}.

To apply the criterion, first find a positive solution \(a,x\) of the stationarity equations \[\begin{aligned}
m_A^2&=12\Lambda a^2-\tfrac32\gamma a+
              \left(2R+\tfrac C3-\tfrac{D}{6a}\right)x,\\
m_\phi^2&=(4\lambda+2\kappa)x+(6R+C)a^2-Da .
\end{aligned}\tag{9}\] The coefficients needed in (7) and (8) follow from \[c=\frac{2aC-D}{6a\kappa}+\frac{x}{9a^2},\qquad e=ca-\frac{x}{3a},
\qquad h=\frac{\gamma-2\kappa ce}{2a},\qquad p=\Lambda-\frac{h+\kappa c^2}{2},
\tag{10}\] together with \(d\) in (7). The auxiliary combination \(e\) is the coefficient of \(A\) in the expansion of \(B\). Appendix A gives the matching for every term of (2).

\section{4. Two transitions out of the SM ground state}\label{two-transitions-out-of-the-sm-ground-state}

To construct the two paths we choose a reference configuration with \(v_A=v_3=M\), so that \(a=x=1\). We take \((\Lambda,\gamma,\lambda,R)=(5,1,1,1/10)\), which satisfies (8) at \(C=D=\kappa=1\) with positive \(m_{\mathrm{col}}^2\). Now set \(C=D=\epsilon\) in the chosen units. Keeping \(a=x=1\) stationary by (9) fixes the mass parameters to \[m_A^2=\frac{587}{10}+\frac{\epsilon}{6},\qquad m_\phi^2=\frac{23}{5}+2\kappa .
\tag{11}\] At \((\epsilon,\kappa)=(1,1)\) the SM orbit is the unique global minimum. The same construction also gives positive input parameters with a local instability. At \(\kappa=1\), any \(0<\epsilon<1/3\) gives \(m_{\mathrm{col}}^2=6\epsilon-2<0\). Appendix B gives the construction and checks the strict inequalities.

\subsection{4.1. A third singular value appears continuously}\label{a-third-singular-value-appears-continuously}

Starting at \((\epsilon,\kappa)=(1,1)\), we keep every coefficient except \(m_A^2\) fixed. Write the mass decrease as \(\delta\), so that \(m_A^2=883/15-\delta\) with \(0\leq\delta<883/15\). The adjoint VEV and the two equal singular values both adjust as \(\delta\) increases. The cost of increasing the third squared singular value falls. Solving (9) on the SM branch and setting the squared mass (4) to zero gives \[\delta_*=\frac{604351+148941\sqrt{2149}}{168540}\simeq44.55236 .
\tag{12}\] The four inequalities in (8) hold from the reference point through \(\delta_*\). Hence the SM vacuum remains the unique global minimum at \(\delta_*\) even though the color-triplet quadratic term has vanished. Above that point the continued SM solution is unstable. The analysis in Appendix B also rules out a different SM orbit as the global minimum on the same path.

What replaces it? For each adjoint configuration, one can first minimize over all Hermitian \(X\). At the optimal adjoint just above \(\delta_*\), the resulting \(X\) is positive definite. This gives a physical global minimum with the first two squared singular values still equal. The third grows as \[x_3=0.04101735\ldots\,(\delta-\delta_*)+O((\delta-\delta_*)^2).
\tag{13}\] The third singular value \(\sqrt{x_3}\) therefore grows as a square root. The new vacuum has two unused \(SU(5)\) columns. One \(SU(2)\) acts on these columns and another pairs the horizontal doublet with its \(SU(5)\) directions. The unbroken Lie algebra is \(\mathfrak{su}(2)\oplus\mathfrak{su}(2)\oplus\mathfrak u(1)\).

The adjoint VEV continues to fall along the rank-three branch. At \(\delta_R=69653/1200+150/7877\simeq58.06321\), this vacuum coexists with \(A=0,\ X=(33/40)I\). As \(\delta\) increases through \(\delta_R\), the ground state switches to the latter. The adjoint VEV jumps and the slope \(dV_{\min}/d\delta=\operatorname{Tr}A^2\) drops to zero. The bifundamental keeps rank three, but now locks all three paired directions to a diagonal \(SU(3)\). The unbroken algebra becomes \(\mathfrak{su}(3)\oplus\mathfrak{su}(2)\). Appendix B derives the full sequence.

\begin{figure}[htbp]
\centering\includegraphics[width=0.96\linewidth]{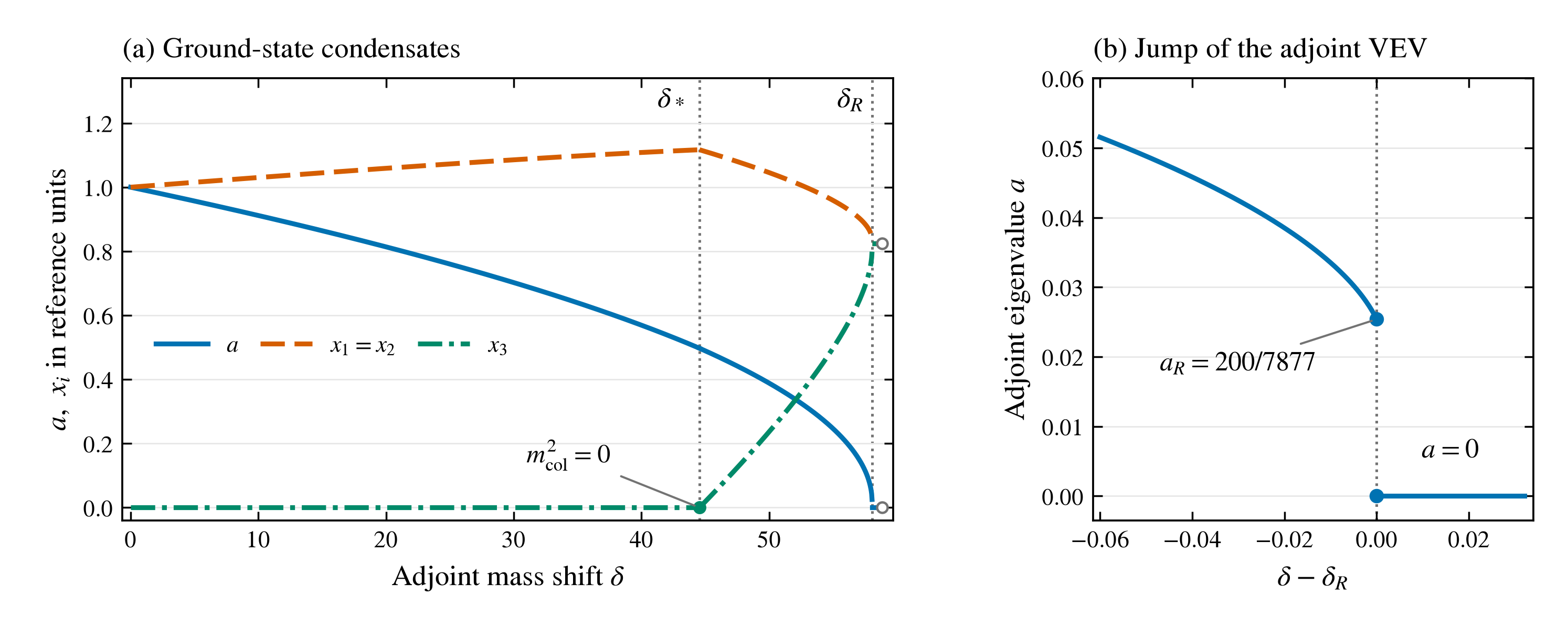}
\par\smallskip\begin{minipage}{.94\linewidth}\small \textbf{Figure 2.} Adjoint eigenvalue \(a\) and bifundamental squared singular values \(x_i\) along the adjoint mass path. At \(\delta_*\) the SM color-triplet squared mass vanishes. On the rank-three branch \(x_3\) grows with the initial slope in (13). The right panel magnifies the jump from \(a_R\) to zero at \(\delta_R\), where \(a_R\) is the positive adjoint eigenvalue at coexistence. Both vacua have rank three.\end{minipage}\end{figure}

\subsection{4.2. A rank-one vacuum wins while the SM stays locally stable}\label{a-rank-one-vacuum-wins-while-the-sm-stays-locally-stable}

For the quartic coupling path we take \(\epsilon=16\), where the stationary energies cross for positive \(\kappa\). As we vary \(\kappa\), (11) keeps the SM solution at \(a=x=1\) by adjusting \(m_\phi^2\). The quartic term favors equal singular values at fixed trace and support. The mixed interactions, however, can favor unequal values when the adjoint eigenvalues split. On the slice \(A=\operatorname{diag}(1-z,1+z,-2)\) with \(z\geq0\), (5) gives \(x_1-x_2=16z/\kappa\) while \(x_1,x_2>0\) and \(x_3=0\). The bifundamental thus favors the first direction as the splitting grows. Appendix C derives this response and makes the global comparison after both fields relax.

The physical Hessian at the SM vacuum is positive throughout \(18/5\leq\kappa\leq37/10\). The rank-one vacuum already lies below it at the lower endpoint. By the upper endpoint the SM vacuum is the unique global minimum. We locate the crossing by comparing the stationary energies obtained by algebraic elimination \cite{maniatis-et-al-2007}. The two minima coexist at \(\kappa_c\simeq3.65230\). The squared singular values are \((1,1,0)\) at the SM vacuum and \((x_c,0,0)\) at rank one, where \(x_c\simeq1.62011\). The rank-one adjoint eigenvalues are approximately \((0.61425,1.37315,-1.98740)\), and we denote the first eigenvalue, paired with \(x_c\), by \(a_c\).

As \(\kappa\) increases through \(\kappa_c\), the slope of \(V_{\min}-V_{\rm SM}\) drops from \(1+(x_c-1)^2\) to zero. This establishes a first-order transition. The rank-one minimum leaves four unused \(SU(5)\) columns. Its distinct adjoint eigenvalues preserve two horizontal diagonal generators, giving the unbroken algebra \(\mathfrak{su}(4)\oplus\mathfrak u(1)^2\). At the SM vacuum the lightest physical scalar is a weak triplet, with squared mass \(0.1403\) in units of \(M^2\) at coexistence. If the SM stationary branch is continued past the crossing toward smaller \(\kappa\), this squared mass reaches zero at \(\kappa=384/107\simeq3.5888\). The change of global minimum comes first.

\begin{figure}[htbp]
\centering\includegraphics[width=0.96\linewidth]{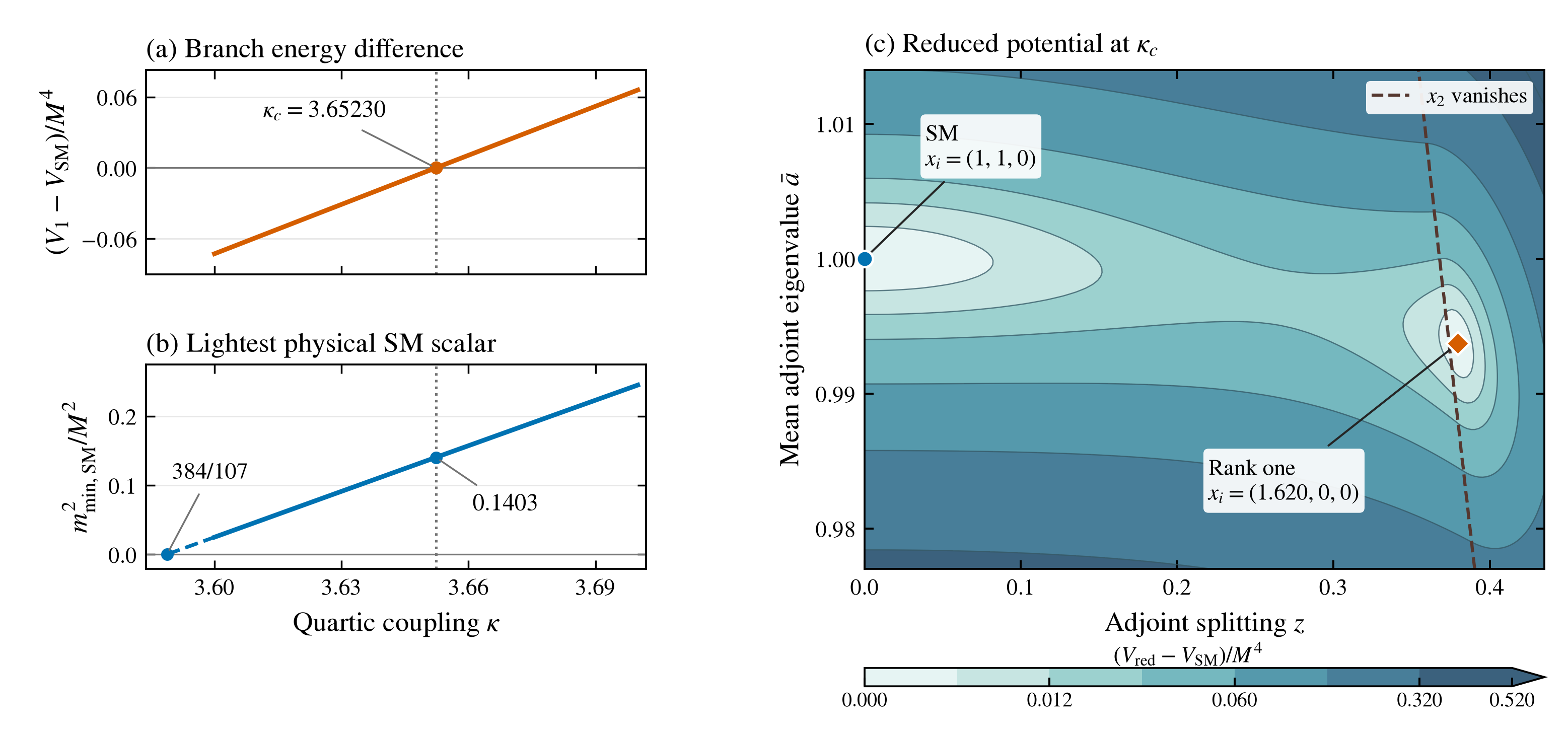}
\par\smallskip\begin{minipage}{.94\linewidth}\small \textbf{Figure 3.} The upper panel on the left shows \(V_1-V_{\rm SM}\), where \(V_1\) is the energy of the rank-one stationary branch. The lower panel shows the lightest physical SM scalar squared mass. The dashed extension follows the SM stationary branch to the point where this mass vanishes. The right panel shows \(V_{\rm red}\) at \(\kappa_c\) for each \(A=\operatorname{diag}(\bar a-z,\bar a+z,-2\bar a)\), with mean eigenvalue \(\bar a\) and half splitting \(z\geq0\). The dashed curve marks the boundary where \(x_2\) vanishes. The two marked configurations are the coexisting global minima established in Appendix C.\end{minipage}\end{figure}

\FloatBarrier
\subsection{4.3. What changes when the couplings vary independently?}\label{what-changes-when-the-couplings-vary-independently}

At the reference point the inequalities are strict, \(m_{\mathrm{col}}^2>0\), and the two stationarity equations have a nonsingular Jacobian with respect to \(a,x\). The SM global minimum therefore persists on an open set of the nine input coefficients. Appendix D gives a finite version of this result. Up to \(\delta_*-\tfrac12\) along the adjoint mass path, each of the other eight coefficients may vary independently by \(22451/2^{23}\simeq0.00267637\) in the chosen units. This half-width is the lower endpoint certified by bisection at the stated cutoff.

The two minima at the first-order transition also persist under small independent variations of the couplings. Define \(\Delta=V_1-V_{\rm SM}\) for their continued energies. At coexistence, differentiation with the other coefficients fixed gives \(\partial_\kappa\Delta=x_c^2-2>0\). Thus \(\Delta=0\) defines a local analytic hypersurface of coexistence. The sign of \(\Delta\) selects one global minimum on either side. Varying the mixed cubic coupling \(D\) moves the surface with slope \(d\kappa_c/dD\simeq-1.60837\) at fixed other coefficients, because \(\partial_D\Delta=2-a_c x_c\). The energy crossing persists when \(C\) and \(D\) vary separately. Appendix C gives the continuation and the exclusion of additional minima.

\FloatBarrier
\section{5. Discussion}\label{discussion}

The two paths show why a mass can be decisive in one setting and insufficient in another. Along the adjoint mass path the global bound holds to the point where the third singular value opens. Even at the reference point, where the color-triplet squared mass is positive, configurations of rank three have energies arbitrarily close to the minimum. At the reference adjoint VEV, \(X=\operatorname{diag}(1,1,y)\) with \(y>0\) has energy excess \(4y+2y^2\). The equality conditions determine which orbit attains the infimum. Along the quartic coupling path, a different orbit attains it while the SM vacuum is still locally stable.

Vacuum selection by itself leaves the two VEV scales free. Starting from an SM minimum with equal scales, the potential \(V(A/s_A,\phi_3/s_\phi)\) defines a new theory with VEV ratio \(s_A/s_\phi\) for any positive \(s_A,s_\phi\). This preserves the energy ordering and unbroken symmetry while changing the couplings. Predictions for gauge thresholds or nucleon decay require further information. Fermion mixing provides one example in the related \(SU(5)\times U(2)_H\) model \cite{ibe-et-al-2025}.

The analysis concerns the two scalar fields at tree level and zero temperature. In the rank-one example the SM vacuum has a light weak triplet. Radiative corrections to the mass and to the relative vacuum energies can therefore matter, as they do in other GUT potentials \cite{bertolini-et-al-2010}. In the full fake GUT, including its additional scalars and fermions, does the energy crossing still occur before the weak triplet loses local stability? The two thresholds computed here give a concrete comparison for that question.

There is also a broader question for theories in which a bifundamental couples an adjoint to a second gauge group. Which representations allow a mass at a prescribed vacuum to decide the global energy ordering? The fixed-adjoint reduction explains why the relative orientation can be eliminated in this model. The global bound further depends on controlling the adjoint spectrum and fixing the support of the bifundamental at equality. Which other embeddings admit both steps, and when does a separate minimum with a different unbroken group intervene?

\section{6. Conclusion}\label{conclusion}

We derived a criterion in the original couplings for the SM orbit to be the unique tree level ground state. For a stationary SM solution with positive amplitudes, the four strict inequalities reduce this criterion to a nonnegative color-triplet squared mass. The SM vacuum remains unique at zero squared mass. Along the adjoint mass path the third bifundamental singular value grows continuously beyond that point. At a later first-order transition the adjoint VEV jumps to zero and the bifundamental retains rank three.

Along the quartic coupling path, a distinct rank-one minimum with split adjoint eigenvalues crosses the SM vacuum in energy. The two vacua coexist at a first-order transition, and all physical scalar squared masses at the SM vacuum are still positive there. Coexistence persists locally when the couplings vary independently. Across this surface, the gauge symmetry of the ground state changes while the SM solution remains a local minimum.

\section{Use of Generative AI}

During the preparation of this work, the authors used large language models to assist with language editing of the manuscript and review of the computational code. After using this tool, the authors reviewed and edited the content as needed and take full responsibility for the content of the published article.

\section{Data and Code Availability}\label{data-and-code-availability}

The numerical data for Figures 2 and 3, the exact certificates, and the verification code are available from the Zenodo dataset cited in Ref.~\cite{yu-zhou-zenodo}.

\section{\texorpdfstring{Appendix A. Gauge orbits, minimization over \(X\) and coefficient matching}{Appendix A. Gauge orbits, minimization over X and coefficient matching}}\label{appendix-a.-gauge-orbits-minimization-over-x-and-coefficient-matching}

\subsection{A.1. Which configurations have the SM stabilizer?}\label{a.1.-which-configurations-have-the-sm-stabilizer}

Given a positive semidefinite \(3\times3\) matrix \(X\), the field \(\phi_3=(\sqrt X\ \ 0_{3\times2})\) realizes it. Any two such factorizations have the same row Gram matrix. The corresponding isometry of their row spaces extends to a unitary transformation of the five columns, and its determinant can be adjusted to one on the unused columns. Thus each \(X\) specifies one right \(SU(5)\) orbit. Two pairs \((A,X)\) are gauge equivalent exactly when a horizontal transformation conjugates them simultaneously.

Write \(k=\operatorname{rank}X\), and let \(G_{A,\phi_3}\) be the stabilizer of the two fields. Its projection onto \(SU(3)_H\) is the common centralizer \(C_{SU(3)_H}(A,X)\). Indeed, any transformation commuting with \(A\) and \(X\) can be compensated on the \(k\) occupied columns, with its determinant adjusted on the unused columns. The kernel of this projection consists of the \(SU(5-k)\) rotations of the unused columns. It follows that \[\dim G_{A,\phi_3}=(5-k)^2-1+\dim C_{SU(3)_H}(A,X).
\tag{A1}\] The SM stabilizer has dimension 12. For \(k\leq1\) the kernel alone has dimension at least 15. For \(k=3\) even the full stabilizer has dimension at most \(3+8=11\). This leaves \(k=2\), with a horizontal centralizer of dimension four.

If the two positive eigenvalues of \(X\) are distinct, only two diagonal horizontal generators survive. Hence the eigenvalues coincide and \(X=xP\), with \(P\) the projector onto the occupied plane. The centralizer of \(X\) is then \(S(U(2)\times U(1))\). Preserving all four of its generators requires \(A\) to be scalar on each block. Tracelessness gives \(A=a(3P-2I)\), including \(a=0\). Conversely this pair preserves color \(SU(3)\) on the unused columns, the diagonal weak \(SU(2)\) and one \(U(1)\). This argument applies to all amplitudes with \(x>0\).

\subsection{A.2. Minimization at fixed adjoint}\label{a.2.-minimization-at-fixed-adjoint}

Let \(P_\alpha\) project onto the distinct eigenspaces of \(A\). The matrix \(\bar X=\sum_\alpha P_\alpha X P_\alpha\) retains the diagonal blocks of \(X\), and the discarded blocks are orthogonal to \(\bar X\) in the trace inner product. Removing them preserves positive semidefiniteness, \(S=\operatorname{Tr}X\) and the mixed traces \(\operatorname{Tr}(AX)\) and \(\operatorname{Tr}(A^2X)\). Only the term \(\kappa\operatorname{Tr}X^2\) changes. Its energy cost appears in the first line of (A2). For \(\kappa>0\) every minimum therefore has \([A,X]=0\).

Within each eigenspace of \(A\) choose a basis diagonalizing \(X\). Denote the paired eigenvalues by \(a_i,x_i\) and the occupied set by \(I=\{i:x_i>0\}\). Put \(u_i=m_\phi^2-RT-Ca_i^2+Da_i\) and \(V_A=-m_A^2 T+\Lambda T^2+\gamma\operatorname{Tr}A^3\). For \(\lambda,\kappa>0\) the \(X\)-dependent energy \(\kappa\sum_i x_i^2+\lambda S^2-\sum_i u_i x_i\) is strictly convex. Minimizing it on \(x_i\geq0\) gives \[\begin{aligned}
V(A,X)-V(A,\bar X)&=\kappa\|X-\bar X\|_F^2,\\
x_i&=\frac{\max(0,u_i-2\lambda S)}{2\kappa},
& S&=\frac{\sum_{i\in\mathcal I}u_i}{2(\kappa+\lambda|\mathcal I|)},\\
V_{\rm red}(A)&=V_A-\lambda S^2-\kappa\sum_i x_i^2,
& \mathcal I&=\{i:x_i>0\}.
\end{aligned}\tag{A2}\] At a positive \(x_i\) the first derivative vanishes. At \(x_i=0\) its one-sided value \(2\lambda S-u_i\) must be nonnegative. These two conditions give the expression for \(x_i\) in (A2). When summed over \(i\), its right side is nonincreasing in \(S\), so it intersects the increasing left side \(S\) exactly once. Multiplying each first derivative by \(x_i\) and summing gives the minimized energy \(V_{\rm red}\). Equal \(a_i\) give equal \(x_i\), fixing \(X\) even within a degenerate adjoint eigenspace.

\subsection{A.3. Expansion of the full-field identity}\label{a.3.-expansion-of-the-full-field-identity}

Fix \(a,x>0\). The two matrix polynomials in the bound are \(F_a=(A-aI)(A+2aI)\) and \(B=X+cF_a-x(A+2aI)/(3a)\). Expanding the second gives \(B=X+cA^2+eA+fI\), where \(e=ca-x/(3a)\) and \(f=-2ca^2-2x/3\). Trace cyclicity combines the cross terms in \(\operatorname{Tr}B^2\) for any relative orientation of \(A\) and \(X\). Using \(\operatorname{Tr}A^4=T^2/2\) for traceless Hermitian \(3\times3\) matrices, coefficient matching gives \[\begin{aligned}
\Lambda&=p+(h+\kappa c^2)/2, &\gamma&=2ah+2\kappa ce,\\
m_A^2&=12pa^2+2Rx+3ha^2-\kappa(e^2+2cf),&
m_\phi^2&=4\lambda x+6Ra^2-2\kappa f-da^2,\\
C&=2\kappa c+d, &D&=2ad-2\kappa e,\\
V_{\rm SM}&=-36pa^4-4\lambda x^2-12Ra^2x-12ha^4-3\kappa f^2 .
\end{aligned}\tag{A3}\] The coefficients \(\lambda,\kappa,R\) already multiply the squared trace, the matrix square and the mixed trace in the identity. The equations for \(C,D\) fix \(c,d\). Those for \(\gamma,\Lambda\) then fix \(h,p\). With the masses set by the two SM stationarity equations, the identity holds for arbitrary fields.

Suppose the lower bound is attained. Since \(h,\kappa>0\), both \(F_a\) and \(B\) vanish. Each eigenvalue of \(A\) must equal \(a\) or \(-2a\). Tracelessness fixes their multiplicities to two and one, respectively, and \(B=0\) fixes \(X=x(A+2aI)/(3a)\). By Appendix A.1 these configurations form a single gauge orbit. The argument also applies at \(d=0\).

\section{Appendix B. Reference inputs and the adjoint-mass path}\label{appendix-b.-reference-inputs-and-the-adjoint-mass-path}

\subsection{B.1. Construction of the reference points}\label{b.1.-construction-of-the-reference-points}

Choose an equal-scale reference configuration and use its common VEV \(v_A=v_3\) as the unit \(M\). Then \(a=x=1\). Setting \(\kappa=C=D=1\) in the coefficient map gives \(d=4/9\), \(h=\gamma/2+5/324\) and \(p=\Lambda-\gamma/4-5/108\). For positive interactions the remaining inequality reads \(\Lambda>\gamma/4+5/108+R^2/(4\lambda)\). We take the rational point \((\Lambda,\gamma,\lambda,R)=(5,1,1,1/10)\) strictly inside this domain.

To compare the effect of the mixed operators with that of \(\kappa\), vary \(C=D=\epsilon\) and \(\kappa\) independently. Requiring \(a=x=1\) to remain stationary fixes both masses and gives \[C=D=\epsilon,\qquad m_A^2=587/10+\epsilon/6,\qquad
 m_\phi^2=23/5+2\kappa,\qquad m_{\mathrm{col}}^2=6\epsilon-2\kappa .
\tag{B1}\] In dimensionful notation \(D=\epsilon\) means \(\mu_{3\phi A}=\epsilon M\). At \(\kappa=1\), any \(0<\epsilon<1/3\) gives a negative color-triplet squared mass. For example, \(\epsilon=1/10\) gives \(-7/5\) while all named coefficients remain positive.

At the reference point \(\epsilon=\kappa=1\), the masses are \(m_A^2=883/15\) and \(m_\phi^2=33/5\). The matching coefficients are \((c,p,h,d)=(5/18,127/27,167/324,4/9)\), with \(p-R^2/(4\lambda)=50773/10800\). To vary the original inputs independently, differentiate the right sides of the two SM mass equations with respect to \((a,x)\). The Jacobian has rows \((356/3,11/30)\) and \((11/5,6)\) and determinant \(106679/150\). The stationary solution therefore persists under sufficiently small independent input variations, as do all the strict inequalities.

The adjoint-mass path starts from \(\epsilon=\kappa=1\) and lowers only \(m_A^2\). The quartic path of Appendix C holds \(\epsilon=16\) in (B1). A scan on this path located an energy crossing between \(\kappa=3.6\) and \(3.7\), providing rational endpoints for an exact comparison.

\subsection{B.2. The SM branch and its endpoint}\label{b.2.-the-sm-branch-and-its-endpoint}

Set \(m_A^2=883/15-\delta\), with \(0\leq\delta<883/15\), and fix the other eight inputs at the reference point. Solving the bifundamental stationarity equation for \(x\) and inserting it into the adjoint equation gives \[x(a)=\frac{11}{10}+\frac a6-\frac{4a^2}{15},\qquad
m_A^2=\mathcal M(a)=\frac{53872a^3-1230a^2+503a-165}{900a}.
\tag{B2}\] The adjoint equation has exactly one positive solution. To see this, differentiate (B2) to obtain \(900a^2\mathcal M'(a)=a^2(107744a-1230)+165\). For \(a\geq1/80\) the factor in parentheses is positive. For \(0<a\leq1/80\) the full expression is at least \(165-1230/6400>0\). Thus \(\mathcal M\) increases from \(-\infty\) to \(+\infty\). Since \(\mathcal M(1)=883/15\), lowering \(m_A^2\) moves the solution down from \(a=1\).

For \(a=-u<0\), changing \(a\) to \(u\) at fixed \(x>0\) lowers the energy by \(12u^3+4ux\). At \(a=0\) the derivative with respect to \(a\) is \(-2x\). Together with (A1), these comparisons leave only the positive-\(a\) branch as a possible SM ground state.

Substituting (B2) into the color-triplet squared mass determines its zero and the corresponding mass deformation, \[m_{\mathrm{col}}^2=\frac{53a^2+40a-33}{15},\qquad
a_*=\frac{\sqrt{2149}-20}{53},\qquad
\delta_*=\frac{883}{15}-\mathcal M(a_*)
=\frac{604351+148941\sqrt{2149}}{168540}.
\tag{B3}\] On the interval \(a_*\leq a\leq1\), the remaining coefficients in the full-field bound are \[\begin{aligned}
c&=\frac{82a^2-40a+33}{270a^2},&
e&=\frac{106a^2-55a-66}{270a},\\
d&=1-2c=\frac{m_{\mathrm{col}}^2}{9a^2},&
h&=\frac{1-2ce}{2a},\qquad p=5-\frac{h+c^2}{2}.
\end{aligned}\tag{B4}\] Equations (B2)--(B3) give \(a>2/5\), \(0<x<3/2\) and \(d\geq0\) throughout this interval. The numerator of \(c\) has negative discriminant and positive leading coefficient, while \(d=1-2c\geq0\) bounds \(c\) above. Hence \(0<c\leq1/2\). In the numerator of \(e\), use \(a^2\leq a\) to bound it above by \(51a-66<0\). The identity \(e=ca-x/(3a)\) also gives \(e>-5/4\).

These estimates give \(0<h<45/16\) and \(p>111/32\). The trace inequality requires only \(p>1/400\). The full-field bound thus proves uniqueness up to and including \(\delta_*\). For larger \(\delta\) the SM branch has \(m_{\mathrm{col}}^2<0\). Taking the third squared singular value to be \(y=-m_{\mathrm{col}}^2/4\) at fixed \(a,x\) lowers the energy by \((m_{\mathrm{col}}^2)^2/8\).

\subsection{B.3. Full-rank minima beyond the SM endpoint}\label{b.3.-full-rank-minima-beyond-the-sm-endpoint}

For \(\delta\geq\delta_*\), first minimize at fixed \(A\) over all Hermitian \(X\). The resulting energy \(W(A)\) is a lower bound on the physical potential. Completing the square gives the minimizing matrix \(X_u\) and the cost of any displacement from it, \[\begin{aligned}
U&=(33/5-T/10)I-A^2+A,\qquad X_u=\tfrac12(U-\tfrac14\operatorname{Tr}(U)I),\\
V(A,X)&=W(A)+\operatorname{Tr}\big[(X-X_u)^2\big]+[\operatorname{Tr}(X-X_u)]^2,\\
W(A)&=\alpha T^2+\beta T+\Gamma\operatorname{Tr}A^3-3267/400,\\
\alpha&=7877/1600,\qquad \beta=\delta-69653/1200,\qquad \Gamma=3/2 .
\end{aligned}\tag{B5}\] Fix \(T=6a^2\) with \(a\geq0\). Extremizing \(\operatorname{Tr}A^3\) at fixed trace and norm gives the same quadratic equation for each eigenvalue. For \(a>0\), comparing the two repeated-eigenvalue spectra gives the minimum \(-6a^3\) at \((a,a,-2a)\) up to permutation. Since \(\Gamma>0\), this spectrum minimizes \(W\) at fixed \(T\).

The remaining energy relative to \(a=0\) is \(6a^2(6\alpha a^2-\Gamma a+\beta)\). A positive minimum is degenerate with \(a=0\) when the quadratic in parentheses has a double root. This gives \[a_R=\frac{\Gamma}{12\alpha}=\frac{200}{7877},\qquad
\beta_R=\frac{\Gamma^2}{24\alpha},\qquad
\delta_R=\frac{69653}{1200}+\frac{150}{7877}\simeq58.06320945 .
\tag{B6}\] At \(\delta_R\) the relative energy factorizes as \(36\alpha a^2(a-a_R)^2\). For \(\delta>\delta_R\) the added term \(6(\delta-\delta_R)a^2\) selects \(a=0\) uniquely. For \(\delta<\delta_R\) the trial value \(a_R\) has lower energy than \(a=0\), and the larger positive stationary root is the unique radial minimum. Inserting that root into \(X_u\) gives \[a_+=\frac{3\Gamma+\sqrt{9\Gamma^2-192\alpha\beta}}{48\alpha},
\qquad x_{1,2}=\frac{33+20a_++7a_+^2}{40},\qquad
x_3=\frac{33-40a_+-53a_+^2}{40}.
\tag{B7}\] The stationary equation gives \(\delta=69653/1200+9a_+/4-23631a_+^2/400\), decreasing with \(a_+\) for \(a_+\geq a_R\). At \(\delta_*\) one has \(a_+=a_*\) and \(x_3=0\). For \(\delta_*<\delta\leq\delta_R\) the nonzero branch has \(a_R\leq a_+<a_*\) and all three \(x_i>0\). Its \(X_u\) is therefore feasible and attains the lower bound (B5). The \(a=0\) solution gives \(X_u=(33/40)I\), also feasible. For each minimizing \(a\), equality in the adjoint cubic bound and uniqueness of \(X_u\) fix a single gauge orbit.

Differentiating (B7) at \(\delta_*\) gives \(x_3'(\delta_*^+)=(1+53a_*/20)/(23631a_*/200-9/4)\simeq0.04101735\). The third singular value grows as \(\sqrt{\delta-\delta_*}\). On the full-rank branch with \(a_+>0\), (A1) leaves an \(SU(2)\) on the unused columns, a diagonal \(SU(2)\) on the repeated pair, and a \(U(1)\). At \(a=0\) the three equal squared singular values give a diagonal \(SU(3)\), while the unused columns retain \(SU(2)\). As \(\delta\) increases through \(\delta_R\), the ground-state slope \(dV_{\min}/d\delta=T\) drops from \(6a_R^2\) to zero.

\section{Appendix C. The SM and rank-one coexistence surface}\label{appendix-c.-the-sm-and-rank-one-coexistence-surface}

\subsection{C.1. Local stability and the endpoints of the comparison}\label{c.1.-local-stability-and-the-endpoints-of-the-comparison}

Take \(\epsilon=16\) in (B1) and let \(\kappa\) run over \([18/5,37/10]\). The SM solution stays at \(a=x=1\). Its color-triplet squared mass is \(96-2\kappa\) and its physical weak-doublet squared mass is \(304/3\). Expanding in canonically normalized real fields gives \[\begin{aligned}
M^2_{(\mathbf1,\mathbf3)}&=\begin{pmatrix}107/6&16\\16&4\kappa\end{pmatrix},&
\det M^2_{(\mathbf1,\mathbf3)}&=\frac{214}{3}\kappa-256,\\
\det M^2_{(\mathbf1,\mathbf1)}&=\frac{1454(2+\kappa)-(86/5)^2}{3}.
\end{aligned}\tag{C1}\] The singlet diagonal entries are \(727/6\) and \(4(2+\kappa)\). Both determinants in (C1) increase with \(\kappa\), starting at \(4/5\) and \(65388/25\), respectively, at \(18/5\). The triplets, doublet and singlets account for all 18 physical real modes, leaving the 20 Goldstone directions required by the stabilizer dimension \cite{ibe-et-al-2022}. The SM Hessian is therefore positive transverse to the gauge orbit throughout the interval. Continuing the SM branch to smaller \(\kappa\) places the weak-triplet zero at \(\kappa=384/107\simeq3.588785\).

Eliminating \(x\) from the SM stationarity equations at \(a>0\) gives \[(a-1)\big[(9000\kappa+11111)a^2+(8775\kappa+20621)a+400\kappa+920\big]=0 .
\tag{C2}\] The quadratic factor has positive coefficients, so \(a=1\) is the only positive solution. For \(a=-u<0\), changing \(a\) to \(u\) at fixed \(x>0\) lowers the energy by \(12u^3+4Dux\). At \(a=0\) the derivative with respect to \(a\) is \(-2Dx\). Thus any SM ground state on this path must be the tracked solution.

At \(\kappa=18/5\), rounding the numerically located rank-one solution to eighths gives the feasible field \[A=\operatorname{diag}(5/8,11/8,-2),\qquad X=\operatorname{diag}(13/8,0,0),
\qquad V-V_{\rm SM}=-237/5120 .
\tag{C3}\] At this endpoint, isolating all stationary energies gives a rank-one minimum \(0.0726434727\,M^4\) below the SM energy to the digits shown. At \(\kappa=37/10\) the same calculation finds the SM orbit to be the unique global minimum. At both endpoints \(m_{\mathrm{col}}^2>0\), while the matching coefficient \(h\) takes the values \(-883/810\) and \(-30997/29970\), respectively. The sufficient inequalities leave both orderings open.

For fixed fields \(\Phi\), define their excess energy by \(D_\Phi(\kappa)=V(\Phi;\kappa)-V_{\rm SM}(\kappa)\), and put \(E(\kappa)=\min_\Phi D_\Phi(\kappa)\). Retuning \(m_\phi^2\) as in (B1) makes \(D_\Phi\) affine in \(\kappa\) with slope \(\operatorname{Tr}X^2-2S+2\). Its minimum over fields is concave. Since the SM fields always give zero, \(E\leq0\) and its zero set is an interval containing \(37/10\).

The quartic bound \(V_4\geq5T^2+S^2\) puts all minimizers in a common compact set. The strict mass bounds and compactness of the SM orbit give a fixed neighborhood in which only this orbit can minimize throughout the interval. At \(37/10\) the energy on the compact complement is strictly higher. The gap persists just below \(37/10\). At the midpoint \(73/20\), a finer rational trial field gives \(D_\Phi(73/20)<0\). The data and code repository gives its coordinates and exact energy difference.

It follows that the lower endpoint \(\kappa_c\) of the zero set lies strictly inside \(J=[73/20,37/10]\). As \(\kappa\) approaches \(\kappa_c\) from below, all minimizing fields remain outside the SM neighborhood. A convergent subsequence therefore yields a distinct global minimum at \(\kappa_c\).

\subsection{C.2. Identification of the degenerate minimum}\label{c.2.-identification-of-the-degenerate-minimum}

Reference \cite{maniatis-et-al-2007} used algebraic elimination to enumerate Higgs stationary points in the next-to-minimal supersymmetric standard model. Here (A2) first fixes the nonzero squared singular values for each support. At each rank choose the labels so that directions 1 and 2 are either both occupied or both empty. Write the adjoint eigenvalues as \(((\sigma+\omega)/2,(\sigma-\omega)/2,-\sigma)\). Interchanging the first two sends \(\omega\) to \(-\omega\). The relative energy is therefore an even quartic in \(\omega\) with coefficients \(f_0,f_2,f_4\). Its stationary values at fixed \(\sigma\) are \[f_0(\sigma)+f_2(\sigma)\omega^2+f_4\omega^4,\qquad
F(\sigma)=
\begin{cases}
f_0(\sigma),&\omega=0,\\
f_0(\sigma)-f_2(\sigma)^2/(4f_4),&\omega^2=-f_2(\sigma)/(2f_4)>0 .
\end{cases}
\tag{C4}\] All three coefficients depend on \(\kappa\). At each rank \(f_4\) is independent of \(\sigma\) and nonzero on \(J\). A stationary orbit at the SM energy must satisfy \(F=0\) and \(\partial_\sigma F=0\). An adjoint variation at fixed support remains a feasible comparison even if an empty direction has zero first derivative. When an occupied \(x_i\) reaches zero, its configuration belongs to the smaller support.

On the symmetric rank-two branch the SM solution contributes a factor \((\sigma-2)^2\) to the numerator of \(F\). At \(\sigma=2,\omega=0\), (A2) fixes \(X\) uniquely. We can therefore remove this factor and retain every distinct competing orbit. The remaining denominators and polynomial contents have no zeros on \(J\).

\par\medskip\noindent\begin{minipage}{\linewidth}\raggedright \textbf{Table C1.} Candidate crossings with the SM energy on the symmetric and split branches at each rank of \(X\).\par\smallskip{\centering \begin{tabular}{@{}
  >{\raggedright\arraybackslash}p{(\linewidth - 6\tabcolsep) * \real{0.2143}}
  >{\raggedright\arraybackslash}p{(\linewidth - 6\tabcolsep) * \real{0.2143}}
  >{\raggedleft\arraybackslash}p{(\linewidth - 6\tabcolsep) * \real{0.2857}}
  >{\raggedleft\arraybackslash}p{(\linewidth - 6\tabcolsep) * \real{0.2857}}@{}}
\toprule\noalign{}
\begin{minipage}[b]{\linewidth}\raggedright
Rank of \(X\)
\end{minipage} & \begin{minipage}[b]{\linewidth}\raggedright
Occupied directions
\end{minipage} & \begin{minipage}[b]{\linewidth}\raggedleft
Symmetric, \(\omega=0\)
\end{minipage} & \begin{minipage}[b]{\linewidth}\raggedleft
Split, \(\omega^2=-f_2/(2f_4)>0\)
\end{minipage} \\
\midrule\noalign{}

0 & none & 0 & 0 \\
1 & 3 & 0 & 1 \\
2 & 1, 2 & 0 & 0 \\
3 & 1, 2, 3 & 0 & 0 \\
\bottomrule\end{tabular}\par}\smallskip\noindent \emph{Note.} Each entry counts distinct real values of \(\kappa\) in \(J=[73/20,37/10]\) at which the resultant of the numerator of \(F\) and its \(\sigma\) derivative vanishes. These are candidate coupling values before imposing the support inequalities. Several orbits could in principle correspond to one value. The symmetric rank-two entry uses the numerator after removal of the persistent SM factor \((\sigma-2)^2\).\end{minipage}\par\medskip

Only the split rank-one branch has a candidate in \(J\). Its \(\kappa\) is the isolated root of a sextic. At this root the penultimate subresultant is linear in \(\sigma\) and fixes \(\sigma\) uniquely. Both \(\omega^2\) and the one occupied \(x_i\) are strictly positive. The two signs of \(\omega\) exchange the empty directions and yield the same orbit. The data and code repository provides the resultants, the root isolation and the feasibility checks. With the occupied direction listed first, the spectra are \[\begin{aligned}
\kappa_c&\simeq3.65229855402149,\\
\operatorname{eig}A_c&\simeq(0.614251,\,1.373149,\,-1.987400),\\
\operatorname{eig}X_c&\simeq(1.620112,\,0,\,0).
\end{aligned}\tag{C5}\] For the two empty rows in (C5) the one-sided derivatives \(2\lambda S-u_i\) are approximately \(0.15513\) and \(86.95145\), in that order. Both rows therefore remain empty near this solution. The four unused columns carry \(SU(4)\). The distinct adjoint eigenvalues leave two horizontal phase generators, each compensated in \(SU(5)\). The stabilizer algebra is \(\mathfrak{su}(4)\oplus\mathfrak u(1)^2\). Compactness in Appendix C.1 requires a second global orbit at \(\kappa_c\), and the enumeration identifies it uniquely with (C5).

Let \(x_c\) be the positive squared singular value in (C5), paired with the adjoint eigenvalue \(a_c\). On this orbit \(D_\Phi\) has affine slope \(s_c=1+(x_c-1)^2\). Its fields are an admissible trial at \(\kappa_c-t\) for \(t>0\), so \(E(\kappa_c-t)\leq-s_ct\).

For the opposite bound, take a minimizing field at \(\kappa_c-t\). Its relative energy at \(\kappa_c\) is nonnegative. The slope of its affine energy therefore bounds \(-E(\kappa_c-t)/t\) from above. As \(t\to0^+\) these slopes tend to \(s_c\), since the minimizers stay in a compact set outside the SM neighborhood and (C5) is the unique competing orbit there at coexistence. Above \(\kappa_c\), \(E\) vanishes on an interval. The one-sided derivatives are consequently \[E'_-(\kappa_c)=1+(x_c-1)^2\simeq1.38453829,\qquad E'_+(\kappa_c)=0 .
\tag{C6}\] Adding the smooth SM energy back to \(E\) preserves this jump in \(dV_{\min}/d\kappa\).

\subsection{C.3. Variation of the original couplings}\label{c.3.-variation-of-the-original-couplings}

At the SM vacuum the positive singlet block makes the amplitude Jacobian invertible. The implicit function theorem continues the stationary solution analytically with SM symmetry. The Hessian remains positive transverse to the gauge orbit, so this is the unique nearby minimum up to gauge.

At the rank-one vacuum label the adjoint eigenvalues \((u,v,-u-v)\), with \(u\) paired with the nonzero squared singular value and \(v\) the positive eigenvalue on an empty row. The three eigenvalues are distinct and the two empty-row derivatives stay strictly positive under small changes of the inputs. Eliminating the nonzero squared singular value by (A2) yields \[W_1(u,v)=-m_A^2T+\Lambda T^2+\gamma\operatorname{Tr}A^3-
\frac{(m_\phi^2-RT-Cu^2+Du)^2}{4(\lambda+\kappa)},\qquad
T=u^2+v^2+(u+v)^2 .
\tag{C7}\] At (C5), rational enclosure gives \(\partial_u^2 W_1>316\) and \(\det\nabla^2 W_1>27654\). The rank-one solution therefore also extends as a locally unique analytic branch with its original stabilizer.

All quartic coefficients remain positive in a sufficiently small neighborhood of the crossing. In that neighborhood \(V_4\geq\Lambda T^2+\lambda S^2\), with both coefficients bounded away from zero. All minimizing fields consequently lie in one compact set. Remove disjoint open neighborhoods of the two minimizing orbits from this set. On the remaining compact subset the energy gap at coexistence is strictly positive. The gap persists for nearby inputs, where the lower of the two analytic branch energies determines the ground state.

Define \(\Delta=V_1-V_{\rm SM}\), with \(V_1\) evaluated on the rank-one branch. At stationary fields a partial derivative of the energy with respect to an input coefficient equals the invariant it multiplies in the potential. Taking these derivatives at coexistence, with the other eight original inputs fixed, gives \[\partial_\kappa\Delta=x_c^2-2\simeq0.62476,\qquad
\partial_D\Delta=2-a_cx_c,\qquad
\partial_{m_\phi^2}\Delta=2-x_c .
\tag{C8}\] The positive \(\partial_\kappa\Delta\) makes the equal-energy surface a local analytic graph \(\kappa=\kappa_c\) over the other eight inputs. Increasing \(\kappa\) at fixed values of those inputs selects the SM minimum. Varying \(D\) with the other seven inputs held fixed gives \(d\kappa_c/dD=-(2-a_cx_c)/(x_c^2-2)\simeq-1.60837\). Along (B1) the mass also varies, with \(dm_\phi^2/d\kappa=2\). The extra term \(2(2-x_c)\) in the path derivative reproduces (C6).

\subsection{C.4. Splitting the occupied plane}\label{c.4.-splitting-the-occupied-plane}

To split the two occupied adjoint eigenvalues at fixed mean, set \(A=\operatorname{diag}(1-z,1+z,-2)\) with \(z\geq0\), in the row order of Fig. 3. Exchanging the first two rows sends \(z\) to \(-z\) and leaves the energy unchanged. As long as \(x_1,x_2>0\) and \(x_3=0\), (A2) gives \[\begin{aligned}
x_{1,2}&=1-\frac{81z^2}{10(\kappa+2)}\pm\frac{8z}{\kappa},\\
V_{\rm red}(z)-V_{\rm SM}
&=\left(\frac{107}{3}-\frac{128}{\kappa}\right)z^2+
\left(20-\frac{6561}{50(\kappa+2)}\right)z^4 .
\end{aligned}\tag{C9}\] Allowing the two squared singular values to differ lowers the quadratic coefficient by \(128/\kappa\). Minimization over their sum gives the negative contribution to the quartic coefficient. The one-sided gradient for \(x_3\) is \(96-2\kappa+(\kappa-160)z^2/[5(\kappa+2)]\). At \(\kappa_c\) it stays positive until \(x_2\) reaches zero.

Along this path, the positive stationary point of (C9) is a maximum at \(z\simeq0.311\). The boundary \(x_2=0\) occurs at \(z\simeq0.368\), where the energy is still \(0.02504\,M^4\) above the SM value. At the fully relaxed rank-one minimum the mean of the first two adjoint eigenvalues has shifted to \(0.99370\). The lightest physical mode at the coexisting SM minimum is the lighter weak triplet in (C1), with squared mass \(0.14026\,M^2\). The color-triplet squared mass there is \(88.6954\,M^2\).

\section{Appendix D. A finite nine-parameter region}\label{appendix-d.-a-finite-nine-parameter-region}

Let \(\boldsymbol\theta=(\Lambda,\gamma,m_\phi^2,\lambda,\kappa,R,C,D)\) collect the eight inputs held fixed on the adjoint-mass path, and let \(\boldsymbol\theta_0=(5,1,33/5,1,1,1/10,1,1)\) give their reference values. To vary all eight at once while keeping a positive color-triplet squared mass, end the mass segment half a unit before the zero in (B3). This was the closest cutoff tested. Bisection in the common transverse half-width gave the closed region \[m_A^2=883/15-\delta,\qquad 0\leq\delta\leq\delta_*-\tfrac12,\qquad
\max_{1\leq i\leq8}|\theta_i-\theta_{0i}|\leq\frac{22451}{2^{23}} .
\tag{D1}\] The half-width in (D1), approximately \(0.00267637\), is the lower endpoint of the bisection that passed the inclusion and positivity tests below. It gives a sufficient tolerance in the stated units. Its maximal possible value remains unknown.

Subdivide the adjoint amplitude more finely near the cutoff and use (B2) to map the subdivisions to 42 overlapping mass intervals. Let \(\mathcal W\) denote the product of one such interval and the eight transverse intervals in (D1). For each input \(\boldsymbol w\in\mathcal W\) write \(z=(a,x)\) and let \(H(z;\boldsymbol w)\) be the residual of the two SM stationarity equations, taking the right-hand sides minus the input masses.

Let \(Z\) be a box of candidate amplitudes with midpoint \(z_0\). Choose \(Y\) as the inverse amplitude Jacobian of \(H\) evaluated at the midpoints of \(Z\) and \(\mathcal W\). Let \([J]\) enclose the amplitude Jacobian on \(Z\times\mathcal W\). Interval evaluation of the Krawczyk operator \cite{krawczyk-1969} gives the image enclosure \[K=z_0-YH(z_0;\mathcal W)+(I-Y[J])(Z-z_0).
\tag{D2}\] In each cell exact rational arithmetic gives \(K\subset\operatorname{int}Z\) and \(\|I-Y[J]\|<0.020\) in the maximum norm weighted by the two half-widths of \(Z\). Thus, for each fixed input \(\boldsymbol w\), the map \(z\mapsto z-YH(z;\boldsymbol w)\) takes \(Z\) into itself and is a contraction. Its unique fixed point solves the stationarity equations with \(a,x>0\) \cite{moore-1977}.

The solution also belongs to \(K=[a_l,a_h]\times[x_l,x_h]\). Substituting these tighter amplitude bounds and the input bounds into \(d=C/3+D/(3a)-2\kappa x/(9a^2)\) gives \[d\geq C_{\min}/3+\frac{D_{\min}}{3a_h}
-\frac{2\kappa_{\max}x_h}{9a_l^2}.
\tag{D3}\] \par\medskip\noindent\begin{minipage}{\linewidth}\raggedright \textbf{Table D1.} Uniform lower bounds for the five quantities entering the global-minimum test on the joint parameter region (D1).\par\smallskip{\centering \begin{tabular}{@{}lr@{}}
\toprule\noalign{}
Quantity & Uniform lower bound \\
\midrule\noalign{}

\(\lambda\) & \(0.9973\) \\
\(\kappa\) & \(0.9973\) \\
\(h\) & \(0.5079\) \\
\(p-R^2/(4\lambda)\) & \(4.1227\) \\
\(d\) & \(0.01118\) \\
\bottomrule\end{tabular}\par}\smallskip\noindent \emph{Note.} Exact rational interval evaluations of the matching coefficients on all 42 cells give the displayed lower bounds, rounded down. The bound for \(d\) uses (D3). Each bound holds on the entire closed region (D1), including its faces and both mass endpoints.\end{minipage}\par\medskip

The first mass interval starts at zero. All 41 adjacent pairs overlap, and an exact comparison with the radical in (B3) places the final rational upper endpoint above \(\delta_*-1/2\). The data and code repository gives the endpoints, amplitude enclosures and contraction bounds for every cell. With this coverage, the strict signs in Table D1 and the equality conditions of Appendix A.3 establish a unique global SM orbit throughout (D1).

\end{document}